\documentclass[prd,aps,twocolumn,nofootinbib]{revtex4}

\usepackage[utf8]{inputenc}

\usepackage{graphicx}
\usepackage{color}
\usepackage{hyperref}
\usepackage{xcolor}
\usepackage{amsmath}
\usepackage{multirow}
\usepackage{array}

\hypersetup{
    colorlinks,
    linkcolor={red!80!black},
    citecolor={blue!80!black},
    urlcolor={green!50!black}
}

\def\d{{\mathrm d}}

\def\e{{\mathrm e}}

\def\R{{\mathcal R}}

\def\theta{\vartheta}

\def\be{\begin{equation}}
\def\ee{\end{equation}}
\def\ba{\begin{eqnarray}}
\def\ea{\end{eqnarray}}

\def\R{{\cal R}}

\def\lsim{\raise0.3ex\hbox{$\;<$\kern-0.75em\raise-1.1ex\hbox{$\sim\;$}}}
\def\gsim{\raise0.3ex\hbox{$\;>$\kern-0.75em\raise-1.1ex\hbox{$\sim\;$}}}

\begin{document}

\title{Spectral signatures of local sources in the secondary cosmic ray fluxes
}

\author{Z.F.~Zhu$^1$,  A.~Neronov$^{1,2}$, D.~Semikoz$^{1}$ and M.~Kachelrie\ss$^{3}$}

\affiliation{$^1$Université de Paris Cite, CNRS, Astroparticule et Cosmologie, F-75013 Paris, France}

\affiliation{$^2$Laboratory of Astrophysics, Ecole Polytechnique Federale de Lausanne, CH-1015 Lausanne, Switzerland}

\affiliation{$^3$Institutt for fysikk, NTNU, N-7491 Trondheim, Norway}

\begin{abstract}
The locally observed cosmic ray (CR) flux may be composed of the contributions from only a small number of sources, if CRs diffuse slowly in the local Galactic disk. 
In this case, individual nearby sources leave an identifiable imprint on
the spectra of the primary and secondary CR components. These traces, in the form of spectral features, carry information on the source properties, such as their age, distance, and elemental composition. We study the imprints of several known local sources on the primary and secondary CR spectra and propose  that the observed spectral features up to the energy of the CR knee can be interpreted as signatures  of known star formation activity in the Solar neighborhood.
 \end{abstract}

\date{\today}

\maketitle

\section{Introduction}

The elemental composition of the cosmic ray (CR) flux below 100\,TeV has been measured in the last two decades by balloon and satellite-born experiments with increasing precision, revealing several unexpected features in the measured rigidity spectra~\cite{Kachelriess:2019oqu}: The CREAM experiment~\cite{Ahn:2010gv} found  the first evidence for a break at 200--300\,GV rigidity in the spectra of protons and helium, a finding later confirmed by the PAMELA~\cite{Adriani:2011cu} and AMS-02~\cite{Aguilar:2015ooa,Aguilar:2015ctt}  experiments. At higher rigidities, evidence for an additional break was obtained first by NUCELON~\cite{Atkin:2018wsp}. In addition to confirming the hardening at 0.5--1\,TV, a softening at $\simeq 15$\,TV was later found by DAMPE~\cite{DAMPE:2019gys,DAMPE:2023pjt,DAMPE:2025opn} and CALET~\cite{CALET:2022vro}.

Beyond the energy reach of satellite experiments, indirect measurements
performed by ground arrays have been used to determine the composition
of the CR flux \cite{Apel2013,Aartsen2019}. Most recently, LHAASO has performed precise measurements of the all-particle, proton and helium spectra up to the energy of the knee of the CR spectrum \cite{LHAASO_allparticle,LHAASO:2025byy,LHAASO:2025mlf}. The accurate measurement of the mean logarithmic mass by LHAASO provides an additional constraint on the contribution of heavier nuclei to the CR flux in the knee energy range~\cite{data_LHAASO:2024}.

Combined satellite and ground-based measurements  reveal complex spectral features in the CR spectra, with different spectral slopes of different elemental groups and spectral breaks at multiple energies. 
If these breaks are caused by acceleration or propagation effects, the rigidity spectra of  primary nuclei should have the same shape and differ only in their normalization. The breaks in the spectra of secondary nuclei should be twice as large as the one of primary nuclei~\cite{Peleteiro:2024mxm,Blasi:2012yr,Aloisio:2013tda,Evoli:2018nmb}. 

The conventional model for the propagation of Galactic cosmic rays (CR)~\cite{Berezinsky:1990qxi,Strong:2007nh,Kachelriess:2019oqu} assumes that CRs diffuse isotropically within a kiloparsec-scale Galactic halo before escaping from the Milky Way on an energy-dependent time scale, which ranges from tens of millions of years for GeV energy CRs down to hundreds thousand years for CRs with PeV energies. In this 
framework, CRs spread fast across the Galactic disk, so that thousands of sources contribute to the CR flux at any given location in the disk, forming a "sea" of CR particles. The fast isotropic halo diffusion model can successfully explain a wide range of CR observations such as the abundances of secondary CR nuclei produced in interactions of primary CRs during their residence time in the Galaxy~\cite{Evoli:2008dv,Porter:2021tlr,Evoli:2016xgn}. 

However, this model 
can not explain why the positron and antiproton spectra differ by a factor $\simeq 2$,  matching instead the expectations from a common origin in hadronic secondary production~\cite{PhysRevLett.117.091103}. The model is difficult to reconcile with the rigidity dependence of the proton-to-helium ratio~\cite{LHAASO:2025byy} and the plateau in the CR anisotropy amplitude \cite{Savchenko:2015dha,Kachelriess:2015oua}. 

The conventional model is also challenged by recent $\gamma$-ray observations, indicating a much slower spread of high-energy particles around sources in the Galactic disk. 
Observations of gamma-ray halos around sources as Geminga by HAWC~\cite{HAWC:2017kbo}, Fermi-LAT~\cite{DiMauro:2019yvh} and H.E.S.S.~\cite{Mitchell:2021tig}  as well as observations of gamma-rays from dense molecular clouds near supernova remnants~\cite{Gabici:2009ak} can be interpreted with a diffusion coefficient suppressed by two orders of magnitude compared to the value required in the conventional model with fast isotropic diffusion. The presence of slow-diffusion regions with a non-negligible volume-filling factor results in slower effective diffusion in the interstellar medium~\cite{Ewart_2025} and is expected also to influence the abundances of secondary elements~\cite{Jacobs:2023zch}. In addition, numerical simulations  of CR transport in synthetic magnetic turbulent fields suggest a similar suppression of the diffusion
coefficient for parameters typically assumed for the Galactic magnetic field~\cite{Giacinti:2017dgt,Lopez-Coto:2017pbk}. The assumption of fast isotropic diffusion is also not valid in the presence of a dominant ordered magnetic field in the Galactic halo, which can speed up the diffusion along  the ordered field direction by orders of magnitude~\cite{Giacinti:2017dgt,Kuhlen:2022tov}. 

The dominance of the turbulent field in the disk could be either global, or restricted to a fraction of the disk including our local neighborhood. In the latter case, diffusion may be slow mainly in star formation bubbles like the Local Bubble, where the increased star formation leads to an increased mechanical turbulence. Several variations of two-zone diffusion models combining slow and fast diffusion zones have been suggested earlier~\cite{2002ApJ...572L.157D,Tomassetti:2015mha,Recchia:2023mmg,Becker:2024aqj,Jacobs:2023zch}: For instance, Ref.~\cite{Tomassetti:2015mha} implemented a phenomenological two zone-model via a $z$ dependence of the slope of the isotropic diffusion coefficient, $\delta=\delta(z)$, in order to explain the spectral hardening at $\R\simeq 300$\,GV. In the model of Ref.~\cite{Recchia:2023mmg}, CRs diffuse in the disk slowly in the $z$ direction because the regular field is assumed to be mostly parallel to the disk. 

In Ref. \cite{prl}, we have considered the consequences of slow CR diffusion in the local Galactic disk. Slow diffusion reduces the number $N$ of sources contributing to the CR flux, with only tens (instead of thousands) sources contributing to the GV flux, while the number of sources contributing to the flux above TV rigidity drops to $N\sim 1$. As a result, the identification of individual sources contributing to the locally observed CR flux may become possible. Single sources are characterized by source specific (rather than population averaged) spectra with spectral features determined by the source type, age and distance. In Ref.~\cite{prl}, we have suggested that features in different primary CR flux components are imprinted by specific identified astronomical events that occurred over the last ten(s) million years in the Solar neighborhood.

In this work, that is a companion paper to Ref.~\cite{prl}, we develop this idea and identify source specific features in the spectra of CR nuclei, electrons, positrons and antiprotons. We show that these features provide information on the ages and distances to the sources and on the composition of CRs injected by the sources.

\section{Peters' cycles model for proton and helium spectra}
\begin{figure}
    \includegraphics[width=\columnwidth]{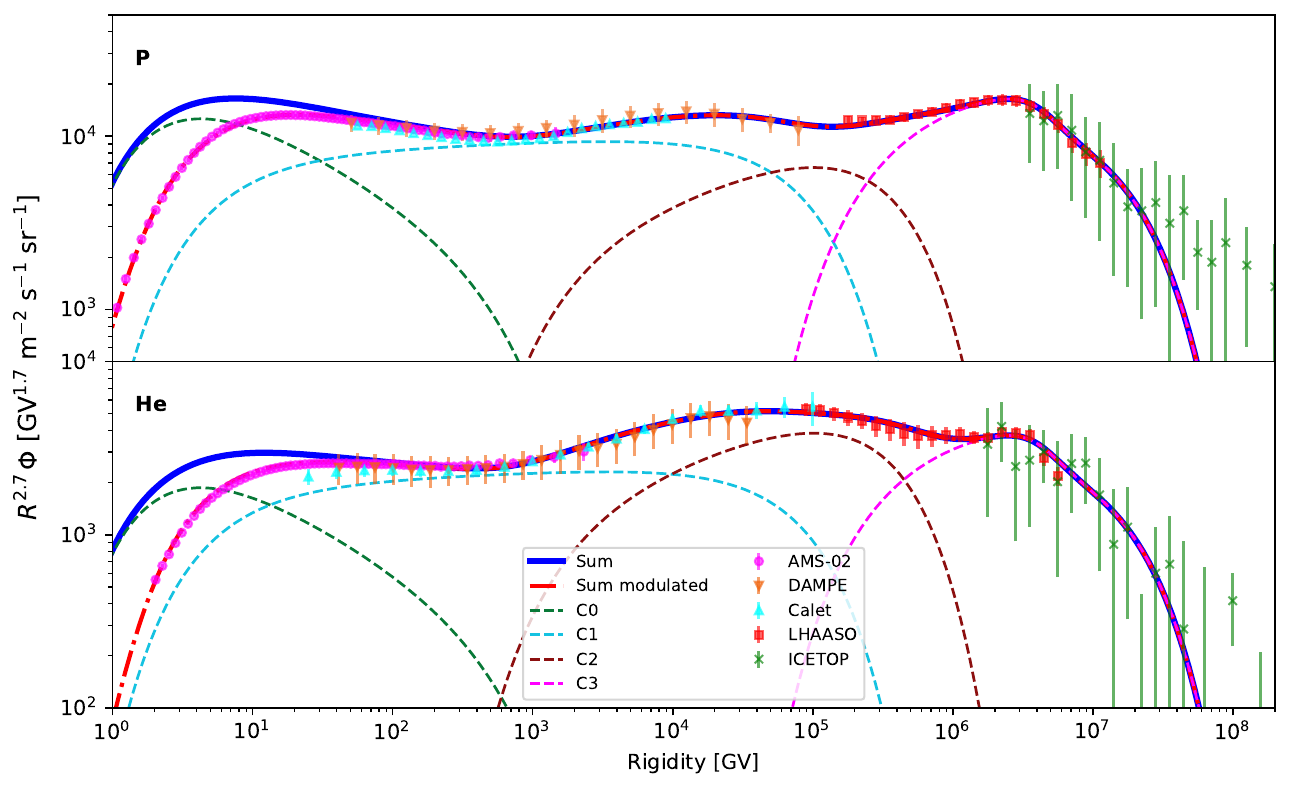}
    \caption{Fit of the proton and helium flux $\Phi$ as function of rigidity $\R$ compared to data from AMS-02~\cite{AMS02_light}, DAMPE~\cite{DAMPE_protons,DAMPE_He}, CALET~\cite{CALET_protons,CALET_He}, LHAASO~\cite{LHAASO:2025byy, LHAASO:2025mlf} and IceTop~\cite{icecubecrnuclei}.}
    \label{fig:pr_he_fit}
\end{figure}

\begin{figure}
    \includegraphics[width=\columnwidth]{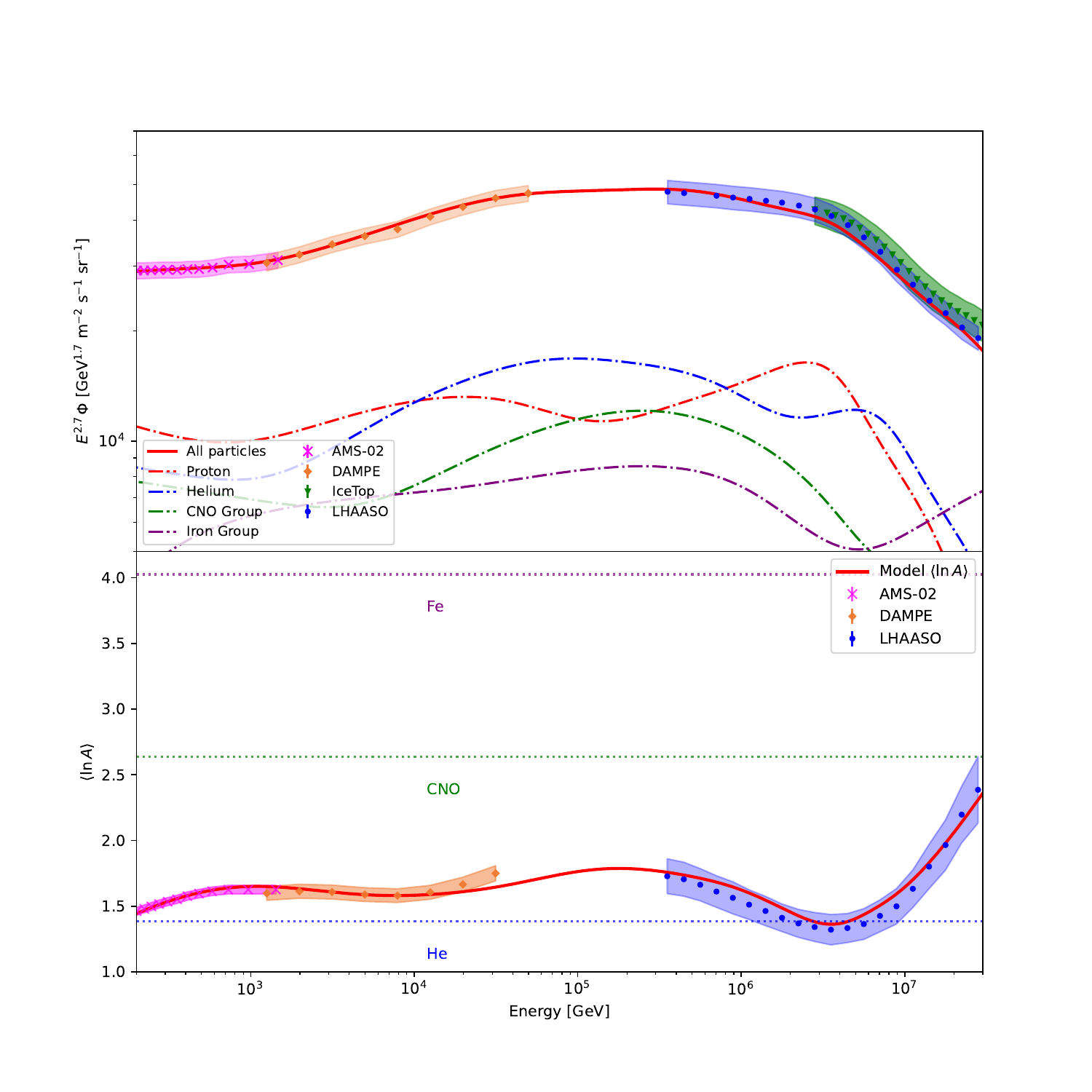}
    \caption{Fit of the all-particle spectrum and the mean logarithmic mass of the CR spectrum compared to data from AMS-02 ~\cite{AMS02_light, AMS02_Mg, AMS02_Fe}, DAMPE~\cite{DAMPE_protons, DAMPE_He, DAMPE_CNO}, LHAASO~\cite{LHAASO_allparticle} and IceTop~\cite{data_Icecube}.}
    \label{fig:total_logA}
\end{figure}

The contribution of different CR nuclei from an individual source to the CR flux is often modeled using Peters' cycles~\cite{Peters1961}, since both the acceleration and the diffusion of CRs depend only on the rigidity $\R$ of CR particles. We implement this idea modeling the Peters' cycles of different sources (or source groups) as power-law templates with exponential cutoffs,
\begin{equation}
\label{eq:template}
    C_i=C_{0,i}\left(\frac{\R}{\R_{0,i}}\right)^{-\Gamma_i}\exp\left(-\frac{\R}{\R_{{\rm he},i}}-\frac{\R_{{\rm le},i}}{\R}\right).
\end{equation}
They are parameterized by the normalization constants $C_{0,i}$, the slopes $\Gamma_{i}$ and the high- and low-energy cut-offs at the rigidities $\R_{{\rm he},i}$, $\R_{{\rm le},i}$ for $i$-th cycle. The overall CR component flux in the interstellar medium is the sum of the fluxes of all cycles. The Peters' cycles are modified at low energies by the effect of solar modulation which we model using the force-field approximation from Ref.~\cite{Evoli:2016xgn}. 
We attempt to fit the spectra of protons and helium nuclei (see Fig.~\ref{fig:pr_he_fit}), together with the logarithmic average atomic number $\langle\ln A\rangle$ (Fig. \ref{fig:total_logA}) with an increasing number of cycles, adding additional cycles until the reduced $\chi^2$ of the fit decreases below $1$. 

The successive inclusion of one, two, three and four cycles yields $\chi^2$ values of 6314.8, 4979.4, 1196.1, and 313.3, respectively. The number of degrees of freedom (d.o.f.) decreases by seven for each additional cycle, from 351 for the single cycle to 330 for four cycles. We find that four different Peters' cycles are needed to describe the data using the template~(\ref{eq:template}). Table~\ref{tab:cycles} presents the fit parameters.  The resulting model of the interstellar CR spectra is represented by thick blue solid lines in Fig.~\ref{fig:pr_he_fit}. Dashed lines show the spectra of the individual cycles {\bf c0} -- {\bf c3}.

The first cycle {\bf c0} is most prominently contributing to the proton and helium spectra in the GV rigidity range, where it provides more than $90$\% of the flux.  The  {\bf c0} cycle is characterized by the softest slope of all the cycles and its high-energy cut-off is below TV rigidity, see Table~\ref{tab:cycles}. In Ref.~\cite{prl}, we have tentatively identified the dominant source of this cycle with the event creating the Local Bubble by multiple supernovae during the initial episode of star-formation activity in the Sco-Cen association. The softness of the spectrum and the presence of the high-energy cut-off can be explained by a gradually declining star-formation and supernova rate in the Sco-Cen association~\cite{2022Natur.601..334Z,Breitschwerdt2016,Ratzenb_ck_2023}.

The {\bf c1} cycle dominates the flux in a wide rigidity range, from $\sim 10$\,GV up to $>10$\,TV.  The high-energy cut-off of this cycle is responsible for the softening of the spectra at $\simeq 14$\,TV rigidity observed by CALET and DAMPE \cite{DAMPE_protons,CALET_protons}. This cycle has been associated in Ref.~\cite{prl} to the last star-formation episode in Sco-Cen \cite{2022Natur.601..334Z,Breitschwerdt2016}, based on the comparison of the timing of this event with the escape time of CRs with TeV energies and on further arguments previously developed in Refs.~\cite{Kachelriess:2015oua,Kachelriess:2017yzq}.

The on-set of the {\bf c2} cycle with its low-energy cut-off in the sub-TV rigidity range explains the hardening of the spectra of protons and helium above 0.1\,TV, observed by PAMELA and AMS-02~\cite{Adriani:2011cu,AMS02_light}. The slope of the spectrum of the {\bf c2} cycle is harder than that of {\bf c1}. The difference in the helium and proton abundances between the {\bf c1} and {\bf c2} cycles provides the explanation for the different shapes of the proton and helium spectra in the 10\,TV rigidity range~\cite{DAMPE_protons,CALET_protons}. The  {\bf c3} cycle provides a fit to the proton and helium spectra in the knee range. Its slope and high-rigidity cut-off are constrained by measurements of LHAASO~\cite{LHAASO:2025byy,LHAASO:2025mlf}. The sources of the {\bf c2} and {\bf c3} cycles have been identified with the Geminga and Monogem supernova in Ref.~\cite{prl} based on the temporal distribution of the star-formation activity in the Solar neighborhood over the last several hundred thousand years (the time scale of escape of PeV CRs).

\begin{table}
    \begin{tabular}{|l|l|l|l|}
    \hline
    Cycle & $\Gamma$ & $\R_{\rm le}$ [GV] & $\R_{\rm he}$ [GV] \\
    \hline
    {\bf c0} & 3.17$\pm$0.14 & 2.05$\pm$0.61 & $(6.46\pm 0.74)\times 10^2$\\
    {\bf c1} & 2.67$\pm$0.05 & 3.78$\pm$1.69& $(9.34\pm 0.32)\times 10^4$ \\
    {\bf c2} & 2.40$\pm$0.10 & $(1.37\pm 0.35)\times 10^3$ & $(3.23\pm 0.86)\times 10^5$ \\
    {\bf c3} & 2.52$\pm$0.31 & $(2.32\pm 0.28)\times 10^5$ & $(1.67\pm 0.07)\times 10^7$ \\
    \hline
    \end{tabular}
    \caption{Parameters of the Peters' cycles fit of the CR nuclei data.}
    \label{tab:cycles}
\end{table}

The fit of the data using prescribed spectral templates for the individual cycles depends on the choice of these templates, and a change of their functional form may result in a somewhat different relative weight of the individual cycles at fixed rigidity. Moreover, the minimal number of cycles necessary in the best-fit model may vary. In this sense, the fit shown in Fig.~\ref{fig:pr_he_fit} is model dependent. Nevertheless, it captures most of the peculiar spectral features in the data, such as the differences in the slopes of proton and helium spectra, as well as breaks at fixed rigidities. Within the slow-diffusion model of Ref.~\cite{prl}, these features carry information on the identity of the sources contributing to the CR flux. 

\section{Peters' cycles model for heavier primary CR nuclei}

\begin{figure*}
    \centering
    \includegraphics[width=1.99\columnwidth]{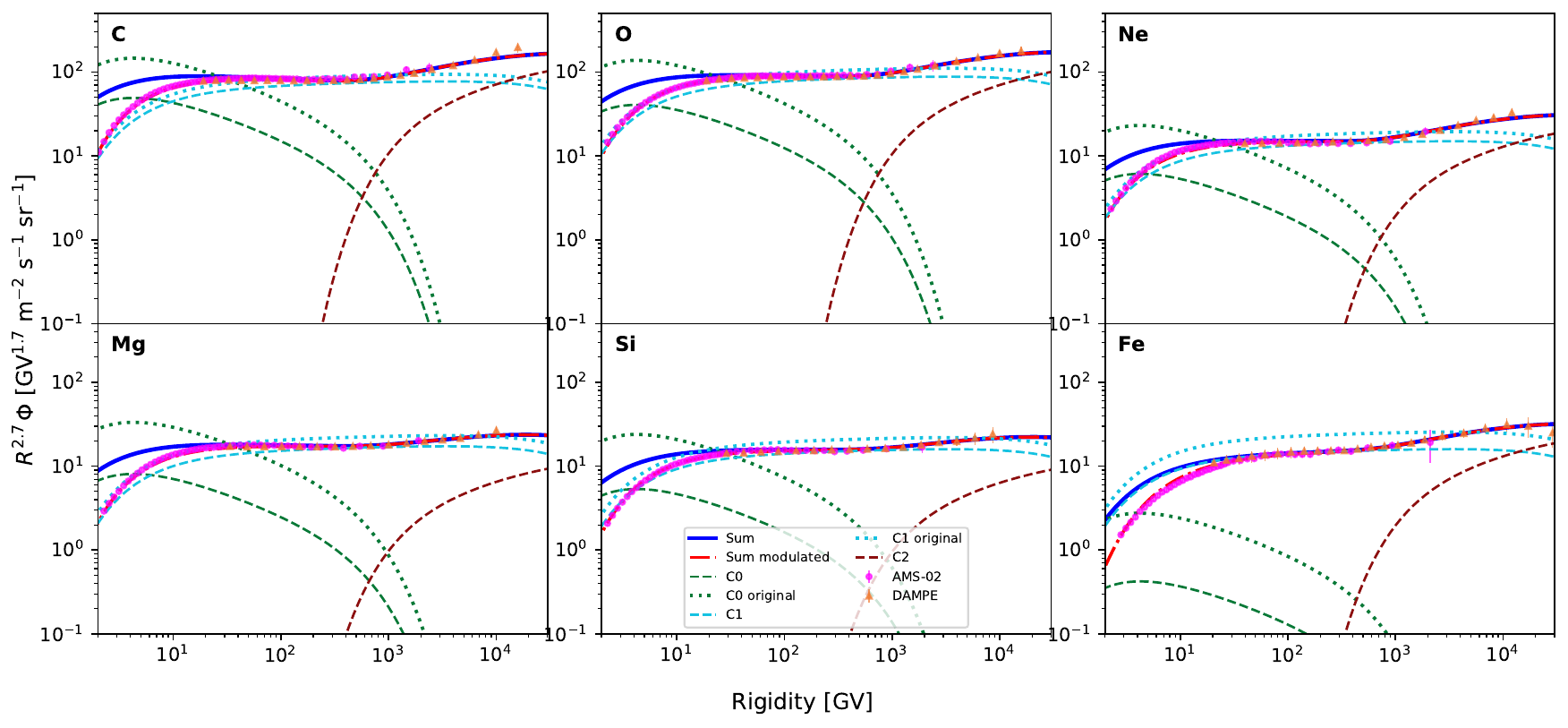}
    \caption{Same as in Fig. \ref{fig:pr_he_fit}, but for heavier elements, C, O, Ne, Mg, Si and Fe.  The data are taken from AMS-02~\cite{AMS02_Mg,AMS02_Fe} and DAMPE~\cite{Dampe_NeMgSi_ICRC,DAMPE:2025opn}. Dotted lines show original Peters' cycles not modified by spallation.
    }
    \label{fig:NeMg}
\end{figure*}

The modeling of the spectra of elements heavier than helium in the Peters cycles framework is somewhat more complicated because spallation reactions modify the shape of the injected rigidity spectra. Within the slow-diffusion model, the cycles {\bf c1}, {\bf c2} and {\bf c3} represent a small number of younger sources that contribute to the CR flux at 10\,TV and above. The escape time of CRs with such rigidities is much shorter than their interaction time scale in the interstellar medium and hence spallation reactions have only a mild effect on the spectral shapes of the {\bf c1}, {\bf c2} and {\bf c3} cycles. Moreover, spallation cross-sections are nearly energy independent so that spallation would only reduce the overall normalization of the flux from a CR source with fixed age, rather than change the spectral shape. 

The only cycle for which the spectral shape is strongly affected by spallation is {\bf c0}. This cycle presumably represents the CR injection by a sequence of successive star formation episodes in the Sco-Cen which were concentrated in episodes 15, 10, 6 and 2\,Myr ago \cite{2022Natur.601..334Z,Breitschwerdt2016}.  In Ref.~\cite{prl}, we approximated this sequence by a continuous injection of CRs during the cycle {\bf c0}, while separating the last supernova(e) over the last 2\,Myr into {\bf c1}.  
The interaction depth $X_{\rm int}$ of CR nuclei is defined by $X_{\rm int}=m_p/\sigma^{\rm inel}$, and corresponds numerically for iron nuclei to 
$X_{\rm int}\simeq 2.5$\,g/cm$^2$ in the rigidity range 10-100\,GV. For carbon, it is $X_{\rm int}\simeq 8$~g/cm$^2$. 
The interaction grammages should be compared to the grammage $X$ crossed by CRs injected at the time $t$,
$X=A_{\rm ISM} m_p n_{\rm ISM} ct\simeq 1\left[t/1\,\mbox{Myr}\right]\left[n_{\rm ISM}/(0.5\,\mbox{cm}^{-3})\right]$\,g/cm$^2$  for 
$n_{\rm ISM}\simeq 0.5$\,cm$^{-3}$ and $A_{\rm ISM} \simeq 1.4$ as the average density and mass number of the interstellar medium. 
Spallation reactions modify the spectral shape significantly, if $X\gtrsim X_{\rm int}$.
We model the  change of the injection spectrum $C_i$ by interactions (in the absence of production by spallation of heavier nuclei) through a rigidity-dependent grammage, $X\propto \R^{-\delta}$. The fit to the data does not result in a measurement of $\delta$, because of a degeneracy of $\delta$ with other fit parameters of the {\bf c0} and {\bf c1} cycles. We have checked that good fits to the data can be found for $\delta$ in the range between $0.3$ and $0.5$. Values in this range can be found at different stages of evolution of CRs injected by past star formation in Sco-Cen, see the Appendix for details. 
Choosing $\delta=1/3$ and adjusting the shape of the {\bf c0} cycle by a rigidity-dependent factor accounting for the spallation reaction, we find the fit for heavier nuclei spectra shown in Fig.~\ref{fig:NeMg}.  The model provides a satisfactory fit to the data, with an overall $\chi^2=292.9$ for 423 d.o.f.\ for six elements.

\begin{figure}
    \includegraphics[width=\columnwidth]{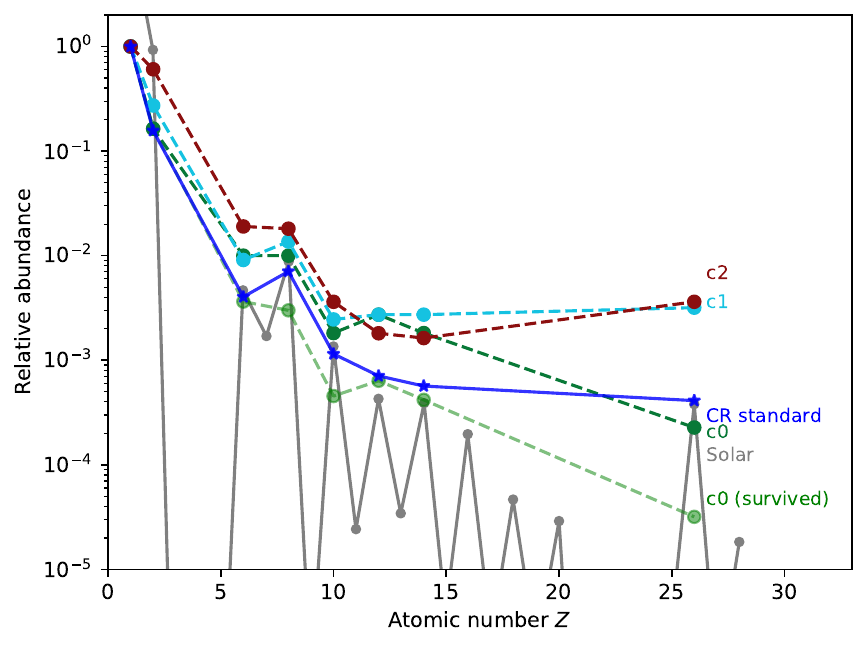}
    \caption{Abundances of nuclei in the four Peters' cycles. 
    }
    \label{fig:abundances}
\end{figure}

The normalization of the fluxes of nuclei belonging to different cycles provides information on the abundance of different elements in the CR flux provided by the source(s) responsible for the cycle. The differences in the relative normalizations from cycle to cycle suggest that different sources inject CRs with different abundance patterns. In Fig.~\ref{fig:abundances}, we show the elemental abundances derived from the best-fit normalizations of elemental fluxes for the four cycles, normalized to protons. These abundances are compared to the abundances of Galactic CRs derived in Ref.~\cite{Cummings_2016} for a fixed energy-per-nucleon of around 80 MeV/n. One can notice that the abundances of heavier elements for all the cycles are increased compared to the results of Ref.~\cite{Cummings_2016}. 
The abundances of the {\bf c1} and {\bf c2} cycles are almost not transformed by spallation.  For {\bf c0}, the calculation of initial abundance lacks precision because of degeneracy of the fit with correction of the Peters' cycle by spallation, as discussed above.  
Remarkably, the source element abundances of {\bf c1}, {\bf c2} show that the medium from which CR particles are injected is enriched in heavy elements, compared to the Solar system (for which abundances are shown by the gray curve, normalized on the standard CR abundance of iron).

\section{Secondary nuclei and the B/C ratio}

\begin{figure}
    \centering
    \includegraphics[width=\linewidth]{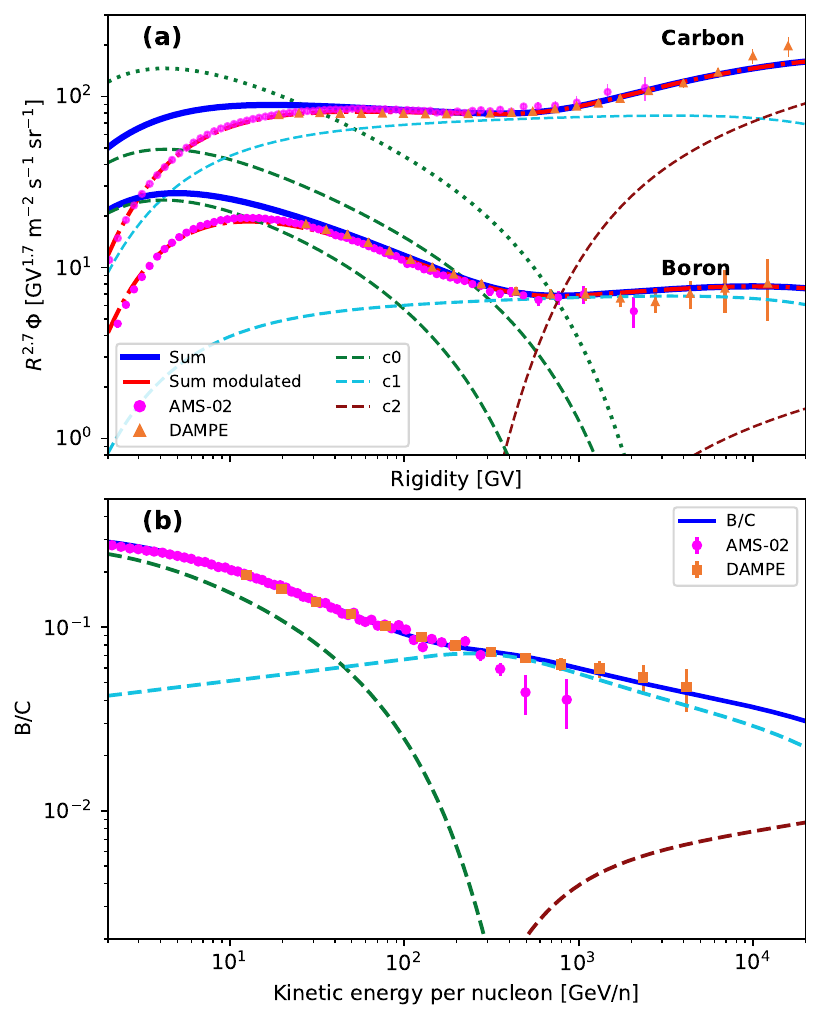}
    \caption{Fit for the carbon and boron spectrum, and the boron-to-carbon ratio with the data from AMS-02~\cite{AMS_B/C} and DAMPE~\cite{DAMPE_B_B/C}, with the upper panel in rigidity and the lower panel in kinetic energy per nucleon. 
    }
    \label{fig:Boron_B/C}
\end{figure}

The abundances of secondary nuclei produced in spallation reactions of primary CR nuclei provide information on the grammage $X$  crossed by CRs during their residence time in the Galactic disk.  Within the Peters' cycles model considered here, the cycles {\bf c1}, {\bf c2} and {\bf c3} are associated with sources with known age so that the grammage crossed by CRs is fixed by the cycle age. This is not the case for {\bf c0} cycle which represents injection of CRs by persistent star forming activity in Sco-Cen association.  

The combination of AMS-02 and DAMPE data shows that the B/C ratio experiences a break at $\simeq 0.1$\,TeV energy/nucleon, see Fig.~\ref{fig:Boron_B/C}. In our model, this break can be interpreted as the end of the dominance of the {\bf c0} component and the onset of the dominance of the {\bf c1} source~\cite{Kachelriess:2018ser,Kachelriess:2015oua}. Fitting the B/C data within the Peters' cycles model framework,  we obtain grammages of $X_{c0} \simeq 15.5 (\R/10\mbox{ GV})^{-1/3}\,\mathrm{g\,cm^{-2}}$ for the {\bf c0} cycle and  $X_{c1} \simeq 1.8\,\mathrm{g\,cm^{-2}}$ for the {\bf c1} cycle for our choice of the rigidity dependence of the grammage for the {\bf c0} cycle. The contributions of the {\bf c2} and {\bf c3} cycles are not well constrained, with an upper limit of $X_{c2} < 0.5\,\mathrm{g\,cm^{-2}}$ for the {\bf c2} component. 

Assuming for the density of the interstellar medium $n_{\rm ISM}\simeq 0.5$\,cm$^{-3}$ and as average atomic number $A_{\rm ISM} =1.4$, one finds the grammage $X=A_{\rm ISM} m_p n_{\rm ISM} ct\simeq 1\left[t/1\mbox{ Myr}\right]\left[n_{\rm ISM}/(0.5\mbox{ cm}^{-3})\right]$~g/cm$^2$ at $\R=10$\,GV as a function of the time $t$ since CR injection.   
The determination of the average grammage of the {\bf c1} component provides a verification of the injection time,  $t_{c1}\sim 1.7\left[n_{\rm ISM}/(0.5\mbox{ cm}^{-3})\right]^{-1}$\,Myr, consistent with the timing of the last star formation episode of the Sco-Cen association. The age of the {\bf c2} source is constrained to be $t_{c2}<0.5\left[n_{\rm ISM}/(0.5\mbox{ cm}^{-3})\right]^{-1}$\,Myr, consistent with the age of the Geminga supernova.  
In the case of the {\bf c0} component, the grammage is consistent with the time since the first star-formation episode 15\,Myr ago in the Sco-Cen association.  Since the grammage is an average, in addition older supernovae should contribute to the {\bf c0} component.

\section{Secondary electrons, positrons and antiprotons}

\begin{figure}
\includegraphics[width=\columnwidth]{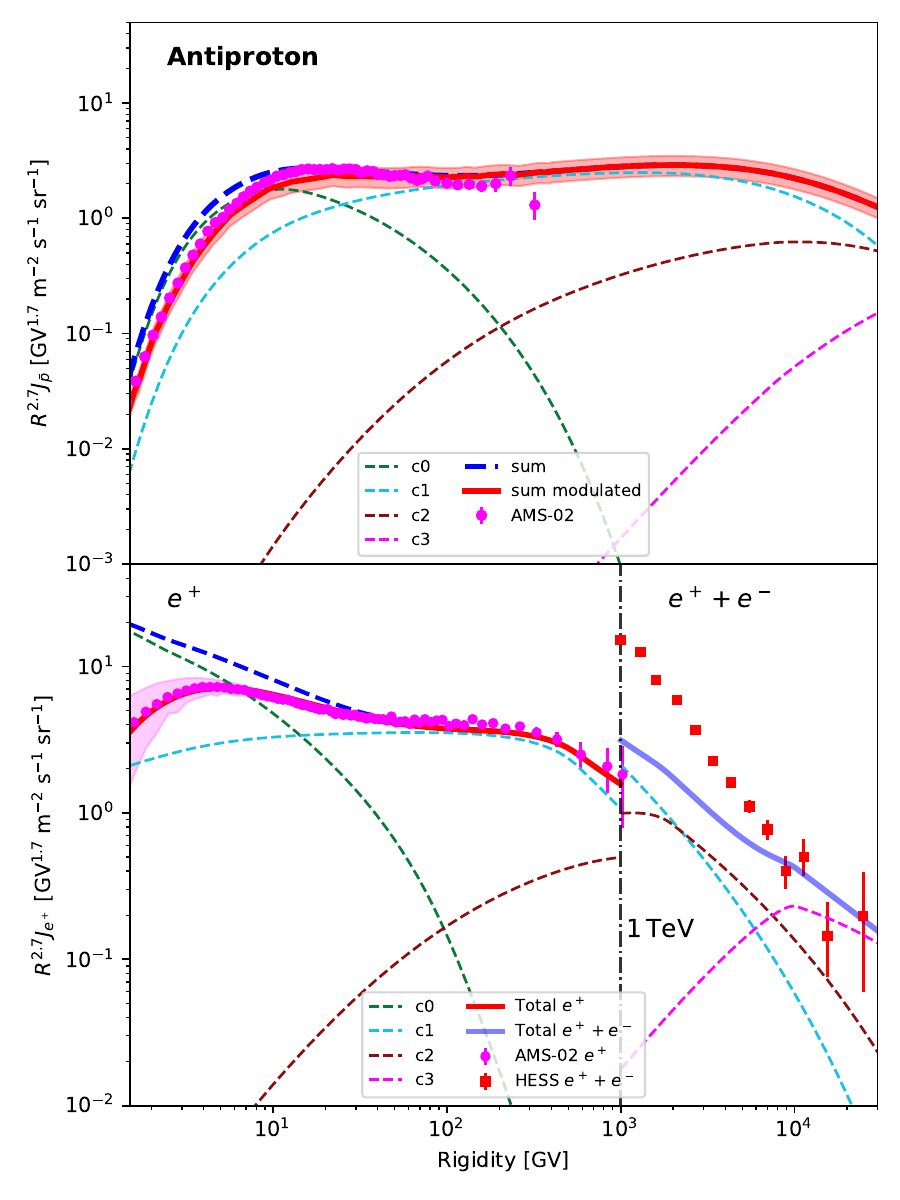}
\caption{Predicted antiproton (top) and secondary electron and positron (bottom) fluxes compared to AMS-02 antiproton data~\cite{AMS_antiproton} (top) and secondary electron and positron~\cite{AMS_positron,HESS_electron} data. The H.E.S.S.\ measurement of the total electron plus positron flux~\cite{HESS_electron} in the bottom panel provides an upper limit on the secondary $e^++e^-$ flux. Color code is the same as in Fig.~\ref{fig:pr_he_fit}. Model lines in the energy range covered by AMS-02 are for positrons only. Above 1~TeV, the model lines are total secondary electron+positron fluxes. }
\label{fig:positrons}
\end{figure}

The ages of the {\bf c1} and {\bf c2} cycles can be independently estimated using measurements of the secondary electrons, positrons and antiprotons injected by the sources. These particles are produced in inelastic scatterings of nuclei with interstellar gas. Having fixed the grammage crossed by primary CRs, the expected flux of electrons and positrons are fixed.  The prediction of our model using the AAFrag cross section~\cite{aafrag,aafrag_python} for electron and positron production is shown in the lower panel of Fig.~\ref{fig:positrons}.  

Contrary to secondary nuclei, electrons and positrons cool radiatively due to synchrotron and inverse Compton energy losses on the time scale 
\begin{equation}
\label{eq:tcool}
    t_{c}\simeq 0.3\left[\frac{E_e}{1\mbox{ TeV}}\right]^{-1}\left[\frac{U}{1\mbox{ eV/cm}^3}\right]^{-1}\mbox{ Myr} ,
\end{equation}
where $U$ is the sum of the energy density of the local interstellar radiation~\cite{2008AAS...212.1810P}  and the magnetic field.  The radiative cooling induces a softening break in the secondary electron and positron spectrum. Such a cooling break is visible in the spectrum of positrons from the {\bf c1} component in Fig.~\ref{fig:positrons}, consistent with the previous estimates of Refs.~\cite{Kachelriess:2015oua,Kachelriess:2018ser}.

The ages of the {\bf c2} and {\bf c3} cycles cannot be constrained by the AMS-02 positron data, because the data do not extend to high enough energies. Nevertheless, the amount of secondary electrons and positrons produced in interactions of CRs from the {\bf c2} and {\bf c3} cycles is not unlimited. It is constrained by H.E.S.S.\ measurements of the total electron plus positron flux in 10\,TeV energy range~\cite{HESS_electron}. The H.E.S.S.\ measurement constrains the flux of all electrons and positrons, both primary (electrons directly injected from CR sources) and secondary. The flux of secondary particles cannot exceed this total flux. The maximal possible contributions of secondary electrons and positrons from interactions of CRs from the {\bf c2} and{\bf c3} cycles are shown by the brown and magenta lines in Fig.~\ref{fig:positrons}. One can see that the H.E.S.S.\ data limit the normalization of electron-positron fluxes from these cycles and constrain the position of the cooling break of the {\bf c2} component. The {\bf c2} source  is constrained to have an age {$t\sim t_c\sim 0.2/[U/(1\mbox{ eV/cm}^{3})]$\,Myr}, while the {\bf c3} age is constrained to {$t\sim t_c\sim 0.03/[U/(1\mbox{ eV/cm}^{3})]$\,Myr}.

Apart from electrons and positrons, CR interactions with the interstellar gas also produce antiprotons. Similar to the secondary nuclei and electron-positron flux, the antiproton flux  scales with the column density of the interstellar gas. To find the expected antiproton fluxes from CRs of different Peters' cycles, we use the cross-section of Ref.~\cite{Korsmeier:2018gcy} and assume the same grammages for the different cycles as in the calculation of the positron flux. The resulting expected antiproton flux is shown in the top panel of Fig.~\ref{fig:positrons}.  One can see that the data fall within the uncertainty band of for our model prediction. This uncertainty band includes the uncertainty of the antiproton production cross-section.

\section{Discussion}

The analysis of the primary and secondary CR spectral components presented above shows that the model with slow diffusion of CRs in the Galactic disk is consistent with the observational data. Moreover, this model provides an explanation for numerous CR spectral features that are challenging to explain within the conventional model of isotropic, fast CR diffusion. 

Within the slow-diffusion model, the number of sources contributing to the locally observed CR flux is moderate, with single sources dominating the flux in different energy intervals above TeV. We have considered a phenomenological description of this fact, modeling the spectra of different CR species with Peters' cycles. Applying this model to the proton and helium spectra, we have identified four distinct Peters' cycles, dominating the flux in different energy ranges, see Fig.~\ref{fig:pr_he_fit}. This model provides a natural explanation for various peculiarities of the data, such as the different slopes of the proton and helium spectra as well as multiple spectral hardenings and softenings at specific energies. Within the physical model considered here, these spectral features are attributed to the peculiarities of the CR spectra from individual sources, such as differences in the abundances of nuclei, characteristic energies above which CRs are able to reach to the Solar system, or above which CRs from the source have already escaped from the Galactic disk. 

Fitting the spectra of heavier nuclei has allowed us to further constrain the characteristics of the different cycles. The relative normalizations of the fluxes of different nuclei provide information on the source abundances of nuclei for the different cycles, see Fig.~\ref{fig:abundances}. We find that the abundance of heavier elements is increased compared to those of the Solar system. This indicates that the medium from which CRs are injected has been processed by star formation, either via a supernova expanding into its own stellar wind or into a super-bubble. 
The effect of super-bubbles on the abundances of CR nuclei  has been already noticed based on an independent analysis of the abundance of low-energy CR elements~\cite{Tatischeff:2021iwh}. Within the slow-diffusion model of Ref.~\cite{prl}, the {\bf c1}, {\bf c2} and {\bf c3} cycles are associated with  the last episode of star formation in the Sco-Cen association, and with the  Geminga and Monogem supernova in the Orion OB2 association. The measurement of the CR abundances in the {\bf c1, c2} and {\bf c3} cycles provide unique data on the chemical composition of these objects at the CR injection time.

The spectral features in the secondary CR flux components provide information on the age of the CR sources.  The measurement of the B/C ratio in the TeV range determines the grammage crossed by CRs from the {\bf c1} cycle and hence constrains the time since the activity of the source responsible for this cycle, see Fig.~\ref{fig:Boron_B/C}. This measurement is confirmed by the observed features in the fluxes of positrons and antiprotons: An independent measurement of the age of the source responsible for the {\bf c1} is given by identification of softening of the positron spectrum at 300\,GeV as a cooling break, see Fig.~\ref{fig:positrons}. The ages of the {\bf c2} and {\bf c3} components are constrained by the H.E.S.S.\ measurements of the total $e^++e^-$ flux in the 10\,TeV energy range. This constraint is consistent with the estimate of the age of the {\bf c2} component assuming that {\bf c2} is responsible for the $\simeq 1$\,TeV bump in the total $e^++e^-$ flux in Ref. \cite{prl}.

Overall, a combined analysis of the spectra of all primary and secondary CR components over a broad rigidity range, from GV to 10\,PV, shows that the data are consistent with the model in which CRs reaching the Earth originate from sources in our local neighborhood, with the bulk of the flux produced during the creation of the Local Bubble in the first episode of star-formation activity in the Sco-Cen association, while the TV flux is dominated by the contribution from the last star-formation episode in this association, and the flux at higher rigidities up to the knee of the CR spectrum being supplied by CRs from the  most recent supernovae in vicinity of the Sun.



\section*{Acknowledgements}

We would like to thank S.~Gabici, G.~Gicinti and M.~Lemoine for useful discussions. This work is partially supported by LabEX UnivEarthS grant.

\appendix

\section{Age distribution and survival probability of c0 CRs}

Let us recall first how in a simple leaky-box approach the age
distribution and the survival probability of CRs are connected.
The survival propability $P_{\rm surv}$ in the presence of interactions
(or decays) is given by
\begin{align}
  P_{\rm surv}(\R) & =\int_0^\infty\d t \: f_{\rm age}(t) \exp(-t/\tau_{\rm int})
  \label{Pt}
  \\
  & =\int_0^\infty\d X\: f_{\rm age}(X) \exp(-X/X_{\rm int}) ,
\end{align}
where $\tau_{\rm int}$ and $X_{\rm int}$ are interaction times and depths,
respectively. In the leaky-box model, the age distribution $f_{\rm age}$
is exponential,
\be
 f_{\rm age}(X)=\frac{1}{X_{\rm esc}}  \exp(-X/X_{\rm esc}) ,
\ee
and then
\begin{align}
P_{\rm surv}(\R)& = \frac{1}{X_{\rm esc}} \int_0^\infty\d X\:
 \exp\left(-\frac{X_{\rm int}+X_{\rm esc}}{X_{\rm int}X_{\rm esc}} X \right)
\\&= \frac{1}{1+X_{\rm esc}/X_{\rm int}} .
\end{align}
Thus the dominance of young CRs softens the exponential suppression
$\propto \exp(-X/X_{\rm int})$ of CRs of fixed age.
Fo the steady-state solution without interactions,
$\partial n/\partial t=n/\tau_{\rm esc}=0$,
it is $n= Q\tau_{\rm esc}$. Combined we obtain the standard result
for the spectral density of primary CRs,
\be 
 n = P_{\rm surv} Q\tau_{\rm esc}
  = \frac{Q\tau_{\rm esc}}{1+X_{\rm esc}/X_{\rm int}}  \,.
\ee

In the case of CRs from the cycle {\bf c0}, we have to restrict the
integration limits in Eq.~(\ref{Pt}). Moreover, we have to take into
account that the age distribution $f_{\rm age}$ is not the one of the
stationary leaky-box model.

For $t<h^2/(2D)$, CR escape from the disk plays no role. We
consider only energies where we can neglect the Gaussian suppression,
so that
\be \label{n_diff}
 n(\R,t)\propto \frac{1}{(2Dt)^{3/2}}\propto (\R t^3)^{-1/2} .
\ee
Assuming continuous sources between $[t_1:t_2]$, the normalisation constant $N$
of the age distribution is then
\be
N^{-1}=\int_{t_1}^{t_2}\d t \frac{1}{(2Dt)^{3/2}} =
\frac{2t_1}{(2Dt_1)^{3/2}}  \: \left[1-(t_1/t_2)^{1/2}\right] .
\ee
In the limit $t_2\to\infty$, the age distribution becomes
\be
 f_{\rm age}(t)= \frac{N}{(2Dt)^{3/2}} = \frac12 (t_1/t)^{3/2} t_1^{-1} 
\ee
for $t>t_1$, and zero otherwise.
This allows to connect in an approximate way the observed spectrum
via $n= P_{\rm surv} Q\tau_{\rm dil}$ to the injection spectrum
$Q$ in the presence of interactions, where $\tau_{\rm dil}\propto \R^{-1/2}$ 
takes into account the energy dependent dilution due to
diffusion, cf.\ with Eq.~(\ref{n_diff}).  In the same limit,
the survival probability $P_{\rm surv}$ can be expressed by the
upper incomplete gamma function as
\be
P_{\rm surv} =
\frac12 x_1^{1/2} \Gamma(-1/2,x_1) 
\ee
with
$\Gamma(s,x)=\int_x^\infty\d t \e^{-t} t^{s-1}$ and
$x_1=t_1/\tau_{\rm int}$.

\bibliography{refs}

\end{document}